\documentclass{iopjournal}
\usepackage{ragged2e}
\usepackage{booktabs}
\usepackage{cite}
\usepackage[table]{xcolor}
\usepackage{array}
\usepackage{caption}
\usepackage{graphicx}
\usepackage[table]{xcolor}
\usepackage{array}
\usepackage{makecell}
\usepackage{booktabs}
\usepackage{graphicx}
\usepackage[table]{xcolor}
\usepackage{makecell}
\usepackage{multirow}
\usepackage{amssymb }

\begin{document}
\justifying

\articletype{Article type} 

\title{Structure-Preserving Prediction of Plasma Turbulence via Permutation Entropy-Guided Learning}

\author{Jiahong Chen, Wenhao Huang, Zhibin Wang and Jian Chen$^{*}$}

\affil{Sino-French Institute of Nuclear Engineering and Technology,
Sun Yat-sen University, Zhuhai 519082, China}

\affil{$^{*}$Author to whom any correspondence should be addressed.}

\email{chenjian5@mail.sysu.edu.cn}

\keywords{Plasma turbulence, Permutation entropy,
Reduced-order modeling, Deep learning, Long-term prediction}

\begin{abstract}
\justifying
Reconstruction and long-term prediction of plasma turbulence using reduced-order models remain challenging, particularly in accurately preserving multiscale spatial structures and temporal statistical characteristics. In this study, we develop a permutation entropy (PE)-guided autoencoder--Transformer framework that incorporates differentiable local ordinal constraints into both field reconstruction and latent-space temporal prediction. By penalizing discrepancies in local relative orderings, the proposed framework introduces structural information that complements conventional pointwise and grad-guided loss functions. We evaluate the framework using two different plasma turbulence systems: Hasegawa--Wakatani drift-wave turbulence and ion-acoustic turbulence. For field reconstruction, the PE-guided approach generally achieves better agreement with the reference power spectra than both the Baseline and Grad-guided models, particularly in the intermediate- and high-wavenumber ranges. For long-term autoregressive prediction, it more effectively preserves local ordinal statistics and temporal correlation characteristics, while mitigating deviations in the autocorrelation functions at long time lags. Furthermore, we investigate the influence of ordinal sequence length on spectral preservation across different wavenumber ranges. The results show that increasing the ordinal sequence length broadens the spatial range of the constraints, while its effectiveness in preserving different spatial scales depends on the underlying turbulence dynamics. Overall, these findings demonstrate the potential of local ordinal constraints to enhance multiscale structural fidelity and temporal statistical preservation in reduced-order modeling and long-term prediction of plasma turbulence.
\end{abstract}

\section{Introduction}

Plasma turbulence drives cross-field transport of particles, heat, and momentum in magnetized plasmas, thereby strongly influencing plasma confinement~\cite{horton1999drift,terry2000suppression,krommes2002fundamental,diamond2005zonal}.
Understanding and predicting turbulent dynamics is therefore essential for elucidating transport mechanisms.
However, plasma turbulence involves nonlinear interactions across a broad range of spatial and temporal scales, giving rise to complex structures such as coherent vortices, streamers, and zonal flows~\cite{tynan2009review,fujisawa2021review}.
These multiscale interactions make the accurate characterization and prediction of turbulent evolution particularly challenging.
Numerical simulations, including gyrokinetic, particle-in-cell (PIC) and fluid-based approaches, have provided important insights into the multiscale dynamics of plasma turbulence~\cite{frieman1982nonlinear,brizard2007foundations,garbet2010gyrokinetic}.
However, these high-fidelity simulations are often computationally demanding, particularly for long-duration simulations~\cite{abel2013multiscale,garbet2010gyrokinetic}.
This limitation motivates the development of efficient approaches without repeatedly performing costly simulations.

Data-driven approaches have emerged as promising tools for predicting plasma turbulence by learning its evolution from numerical simulations or experimental observations.
In particular, previous studies have demonstrated the potential of neural networks for modeling the temporal and spatial evolution of plasma turbulence~\cite{brunton2020machine}.
For instance, Aizawa et al.~\cite{aizawa2022prediction} employed long short-term memory (LSTM) networks to predict turbulent fluctuations measured in the PANTA linear plasma device, demonstrating the feasibility of simultaneously predicting high- and low-frequency components of plasma turbulence. Fukami et al.~\cite{fukami2021model} investigated autoencoder-based dimensionality reduction for laminar and turbulent flows, demonstrating the applicability of autoencoders to nonlinear flow representations. Clavier et al.~\cite{clavier2025generative} developed a surrogate model combining a convolutional variational autoencoder with a recurrent neural network for Hasegawa--Wakatani turbulence.
Their model achieved substantial computational acceleration compared with direct numerical simulations while reproducing important statistical properties of turbulence. 

Despite these advances, improving the fidelity of data-driven predictions remains an important challenge, particularly for turbulent systems characterized by complex multiscale dynamics.
One approach to addressing this challenge is to incorporate physical knowledge into the learning process.
For example, Physics-informed neural networks introduce constraints derived from governing equations into the training objective, encouraging consistency between model predictions and known physical laws~\cite{raissi2019physics}.
Although such approaches provide a principled way to incorporate physical information, their application generally requires an explicit mathematical description of the relevant dynamics. Moreover, enforcing governing-equation residuals can introduce additional computational and optimization challenges.
These limitations motivate the exploration of complementary constraints that can be derived directly from turbulent field data without explicitly evaluating governing-equation residuals.
In particular, incorporating information of the ordinal patters may provide a means of supplementing conventional pointwise learning objectives.
Such an approach offers a potential route to improving the representation of turbulent structures while retaining the flexibility of data-driven reduced-order modeling.

Permutation entropy (PE), introduced by Bandt and Pompe, quantifies signal complexity through the probability distribution of ordinal patterns~\cite{bandt2002permutation}. Its application to plasma turbulence has demonstrated its ability to characterize statistical differences among turbulent fluctuations in laboratory plasmas and the solar wind, with relationships to their spectral properties~\cite{weck2015permutation}. Beyond one-dimensional signals, ordinal-pattern-based complexity analysis has also been extended to two-dimensional spatial patterns~\cite{ribeiro2012complexity, jfm2024ordinal}. However, to the best of our knowledge, the use of permutation entropy to train deep learning models for plasma turbulence reconstruction and prediction has not yet been explored.

Motivated by this, we develop a PE-guided autoencoder--Transformer framework for reduced-order plasma turbulence prediction, with a particular focus on preserving spatial structures during field reconstruction and long-term autoregressive prediction. To assess the contribution of the ordinal constraint, we compare the proposed model with a baseline autoencoder trained using pointwise reconstruction loss alone and a gradient-guided (grad-guided) autoencoder incorporating spatial gradient constraints as an ablation study. The gradient constraint penalizes discrepancies between the spatial gradients of the reconstructed and reference fields, thereby encouraging the model to preserve local spatial variations and gradient-related structural features. This provides a conventional spatial-structure regularization against which the proposed ordinal constraint can be evaluated. Unlike grad-guided constraints, which primarily measure differences in the magnitude and direction of local spatial variations, the ordinal constraint focuses on the relative ordering patterns of local field values. By comparing these three models, we can distinguish the effects of pointwise reconstruction, grad-guided structural regularization, and ordinal structural regularization, thereby assessing whether the improvements achieved by the proposed method arise specifically from the incorporation of local ordinal information. The proposed framework is evaluated using two different plasma turbulence: Hasegawa–Wakatani (HW) drift-wave turbulence and ion-acoustic turbulence (IAT), representing fluid-based and kinetic plasma turbulence, respectively. Both field reconstruction and long-term autoregressive prediction are assessed in terms of spatial morphology, spectral characteristics, and spatiotemporal correlations. Particular attention is given to temporal correlations, which are relevant to turbulent transport. Furthermore, the influence of different ordinal-pattern lengths is systematically investigated to examine how the spatial extent of local ordinal constraints affects the preservation of turbulent fluctuations across different spatial scales.

The remainder of this paper is organized as follows. Section~\ref{2} describes the autoencoder--Transformer framework and the formulation of the PE-guided ordinal constraint. Section~\ref{3} presents and discusses the comparative results for HW and IAW turbulence, with particular emphasis on reconstruction accuracy, multiscale structure preservation, and long-term autoregressive prediction. Finally, Section~\ref{4} provides a summary.

\section{Method}
\label{2}

\subsection{Autoencoder--Transformer reduced-order prediction framework}

\begin{figure}[!ht]
	\centering
	\includegraphics[width=1.0\textwidth]{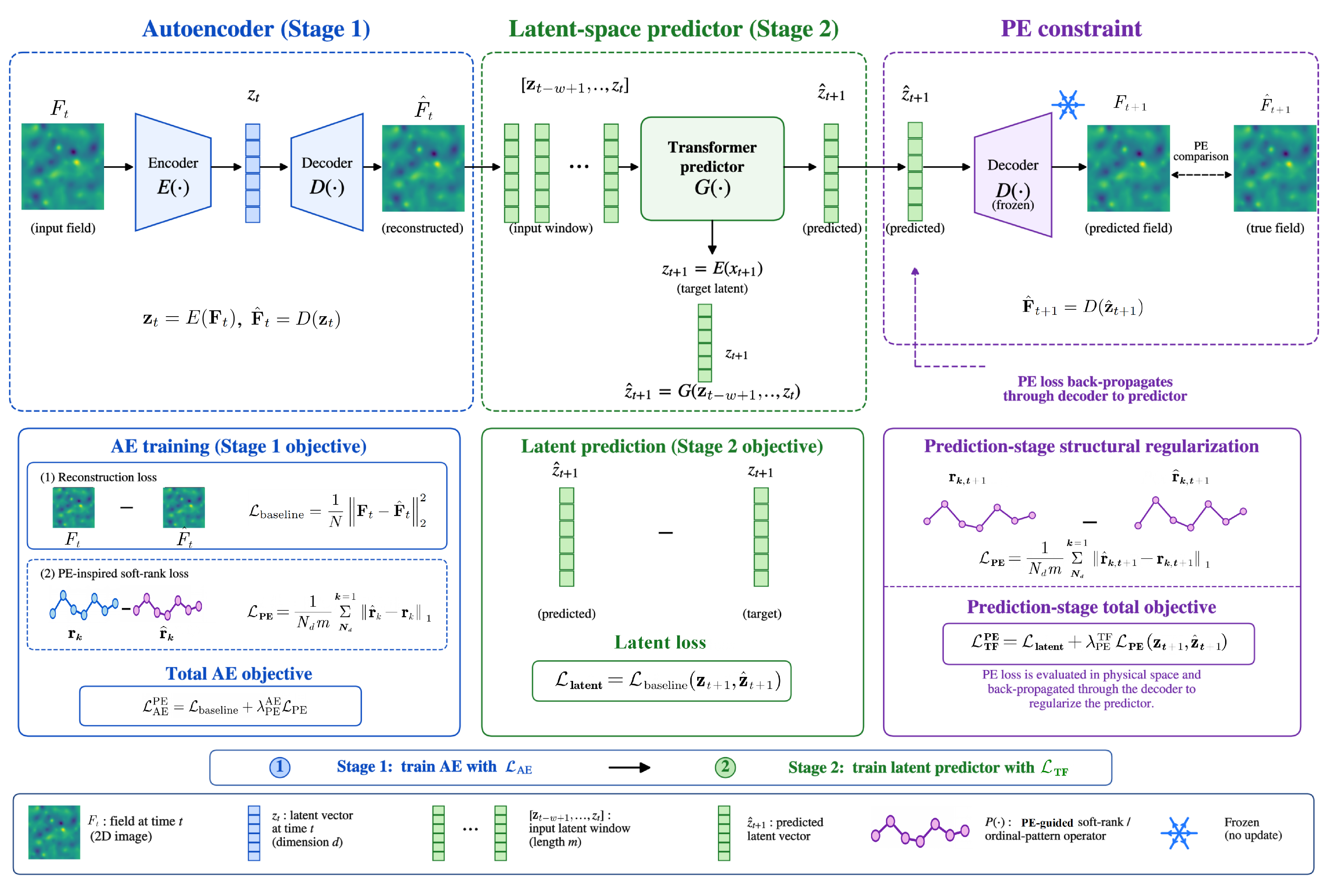}
\caption{
    Schematic of the proposed autoencoder--Transformer reduced-order prediction framework.
}
	\label{Fig01}
\end{figure}

We adopt a reduced-order framework that combines a convolutional autoencoder with a predictor based on the Transformer architecture introduced by Vaswani et al.~\cite{vaswani2017attention}, as illustrated in Fig.~\ref{Fig01}. The autoencoder consists of an encoder and a decoder. Given a physical field $\mathbf{F}_t$ at time $t$, the encoder $E(\cdot)$ maps it into a low-dimensional latent space:
\begin{equation}
    \mathbf{z}_t = E(\mathbf{F}_t),
\end{equation}
where $\mathbf{z}_t \in \mathbb{R}^{d_z}$ denotes the latent vector in the latent space, and $d_z$ is the dimension of the latent space. To obtain the latent vector, convolutional layers are employed to extract local spatial features from the two-dimensional input fields while progressively reducing their spatial resolution.

The decoder $D(\cdot)$ maps the latent vector back to the high-dimensional physical field through a fully connected layer followed by transposed convolutional layers, progressively restoring the spatial resolution:
\begin{equation}
    \hat{\mathbf{F}}_t = D(\mathbf{z}_t),
\end{equation}
where $\hat{\mathbf{F}}_t$ denotes the reconstructed physical field. Together, the encoder and decoder enable the compression and reconstruction of turbulent fields.

After training the autoencoder, the Transformer is employed to predict the temporal evolution in the latent space~\cite{Zhou2021Informer}. Given a sequence of $w$ consecutive latent vectors $\{\mathbf{z}_{t-w+1}, \mathbf{z}_{t-w+2}, \ldots, \mathbf{z}_t\}$, where $w$ denotes the sequence length, the predictor $G(\cdot)$ estimates the next latent vector as
\begin{equation}
    \hat{\mathbf{z}}_{t+1}
    =
    G\left(
    \mathbf{z}_{t-w+1},
    \mathbf{z}_{t-w+2},
    \ldots,
    \mathbf{z}_{t}
    \right).
\end{equation}
The predicted latent vector is subsequently passed through the trained decoder to reconstruct the physical field at the next time step:
\begin{equation}
    \hat{\mathbf{F}}_{t+1}
    =
    D(\hat{\mathbf{z}}_{t+1}).
\label{predicted_decode}
\end{equation}

This autoencoder--Transformer framework enables temporal prediction in a low-dimensional latent space, with the predicted fields subsequently reconstructed in the original physical space. Nevertheless, achieving accurate temporal prediction does not necessarily guarantee the preservation of local spatial structures. Conventional pointwise reconstruction losses primarily measure numerical discrepancies between corresponding points in the original and reconstructed fields, without explicitly constraining the relative ordering of neighboring fluctuations. Consequently, local spatial relationships may not be adequately preserved, even when pointwise errors are small, potentially leading to deviations in fine-scale turbulent characteristics. During long-term autoregressive prediction, such discrepancies may further accumulate and influence the evolution of turbulent structures. To address this limitation, we incorporate a PE-guided ordinal constraint into both autoencoder reconstruction and Transformer prediction training to improve the preservation of local spatial ordering relationships throughout long-term prediction.

\subsection{Permutation entropy-guided ordinal constraint}

Permutation entropy is a statistical measure of signal complexity based on the probability distribution of ordinal patterns. Each ordinal pattern represents the relative ordering of values within a local sequence. For turbulence, this concept can be applied to sequences of neighboring field values along different spatial directions, providing a statistical characterization of their local ordering structures. Unlike pointwise measures, PE captures the distribution of local ordinal patterns and thus provides complementary information on the spatial structures of turbulence.

\begin{figure}[!ht]
    \centering
    \includegraphics[width=0.8\linewidth]{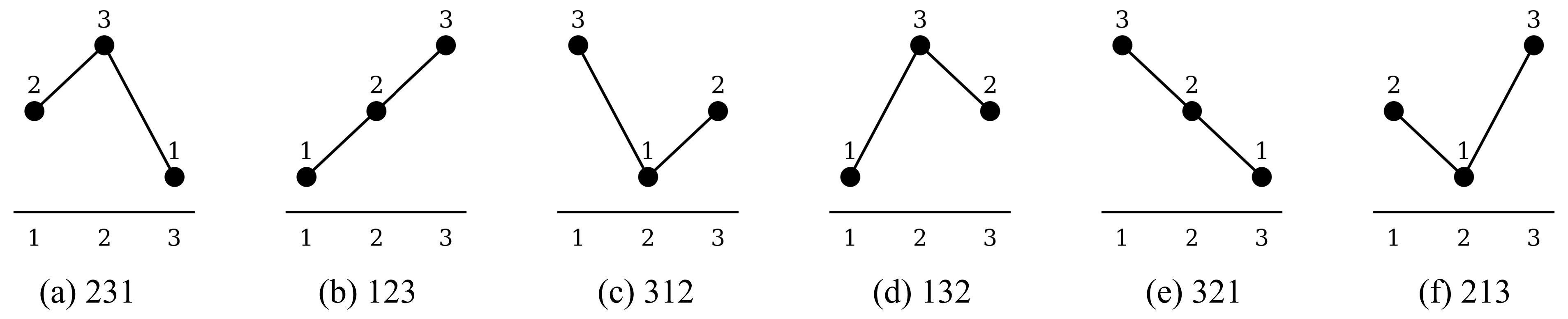}
    \caption{
        Ordinal patterns for ordinal sequence length  $m=3$.
        Each local sequence is mapped to one of the $3! = 6$ possible permutations according to the relative ordering of its values.
        Permutation entropy is computed from the probability distribution of these ordinal patterns.
    }
    \label{Fig02}
\end{figure}
To characterize local ordering relationships, one-dimensional sequences of $m$ consecutive field values are extracted from the physical field. The $k$th local sequence is defined as
\begin{equation}
    \mathbf{s}_{k}
    =
    (s_{k,1}, s_{k,2}, \ldots, s_{k,m}),
\end{equation}
where $k$ denotes the local sequence index, and $s_{k,i}$ represents the $i$th field value in the $k$th local sequence. Based on the relative magnitudes of these values, each local sequence is assigned an ordinal pattern, which represents their relative ordering. For distinct values, there are $m!$ possible ordinal patterns. As illustrated in Fig.~\ref{Fig02}, when $m=3$, each local sequence corresponds to one of $3!$ possible ordinal patterns.

By identifying the ordinal patterns of all extracted local sequences, their occurrence frequencies can be used to construct a probability distribution. Let $p_\pi$ denote the probability of occurrence of the $\pi$th ordinal pattern, where $\pi=1,\ldots,m!$. Based on this probability distribution, the normalized permutation entropy is defined as
\begin{equation}
    H_{\mathrm{PE}}
    =
    -\frac{1}{\log(m!)}
    \sum_{\pi=1}^{m!}p_\pi\log p_\pi,
\end{equation}
where $H_{\mathrm{PE}}\in[0,1]$. A higher PE indicates a more uniform distribution of ordinal patterns and greater diversity in local ordering, whereas a lower PE indicates that fewer patterns dominate, reflecting more regular local ordering.

In this study, PE is incorporated into the autoencoder--Transformer framework as an additional constraint in the loss function. However, determining ordinal patterns involves discrete ranking operations, which are non-differentiable and cannot be directly incorporated into the neural network training process. To address this limitation, the hard ranking operation is replaced with a differentiable soft-ranking approximation~\cite{Cuturi2019}. For the local sequence $\mathbf{s}_{k}$, whose $i$th element is denoted by $s_{k,i}$, the soft rank is defined as
\begin{equation}
    r_{k,i}
    =
    \sum_{j=1}^{m}
    \sigma\left(
    \frac{s_{k,i}-s_{k,j}}{\tau}
    \right),
\end{equation}
where $\sigma(\cdot)$ denotes the sigmoid function, $\sigma(\cdot)=1/[1+\exp(-(\cdot))]$, and $\tau>0$ is a smoothing parameter controlling the sharpness of the approximation. As $\tau$ approaches zero, the sigmoid output approaches one when
$s_{k,i}>s_{k,j}$ and zero when $s_{k,i}<s_{k,j}$.
Summing these smooth pairwise comparisons yields a differentiable
approximation of the rank of each element in the local sequence.

To apply the soft-ranking approach to two-dimensional turbulent fields, local sequences of length $m$ are extracted along the $x$ and $y$ directions from both the original and reconstructed fields. For each direction $a\in\{x,y\}$, the corresponding soft-rank vectors are defined as
\begin{equation}
    \mathbf{r}_{k,a}
    =
    (r_{k,1,a},r_{k,2,a},\ldots,r_{k,m,a}),
    \qquad
    \hat{\mathbf{r}}_{k,a}
    =
    (\hat{r}_{k,1,a},\hat{r}_{k,2,a},\ldots,\hat{r}_{k,m,a}),
\end{equation}
where $\mathbf{r}_{k,a}$ and $\hat{\mathbf{r}}_{k,a}$ denote the soft-rank vectors of the original and reconstructed fields, respectively. For each spatial direction, the total ordinal loss is defined as
\begin{equation}
    \mathcal{L}_{\mathrm{PE},a}
    =
    \frac{1}{N_a m}
    \sum_{k=1}^{N_a}
    \left\|
    \hat{\mathbf{r}}_{k,a}
    -
    \mathbf{r}_{k,a}
    \right\|_1,
\end{equation}
where $N_a$ denotes the total number of local sequences along direction $a$. The total PE-guided ordinal loss is obtained by summing the contributions from both spatial directions:
\begin{equation}
    \mathcal{L}_{\mathrm{PE}}
    =
    \mathcal{L}_{\mathrm{PE},x}
    +
    \mathcal{L}_{\mathrm{PE},y}.
\end{equation}
This loss penalizes differences in local soft-rank vectors between the original and reconstructed fields along both spatial directions, thereby providing an ordinal constraint complementary to the pointwise reconstruction loss. 

The autoencoder--Transformer framework is trained in two stages, with separate objectives for physical-field reconstruction and temporal prediction.
In the first stage, the autoencoder is trained to reconstruct the physical field. The baseline pointwise reconstruction loss is defined as
\begin{equation}
    \mathcal{L}_{\mathrm{baseline}}
    =
    \frac{1}{N}
    \left\|
    \mathbf{F}_t-\hat{\mathbf{F}}_t
    \right\|_2^2,
\end{equation}
where $N$ denotes the total number of spatial grid points in the two-dimensional field, and $\hat{\mathbf{F}}_t$ represents the reconstructed field. 
To account for local spatial variations, a gradient loss is introduced to penalize discrepancies in the spatial gradients between the original and reconstructed fields:
\begin{equation}
    \mathcal{L}_{\mathrm{grad}}
    =
    \frac{1}{N}
    \left\|
    \nabla\mathbf{F}_t
    -
    \nabla\hat{\mathbf{F}}_t
    \right\|_2^2,
\end{equation}
where $\nabla=(\partial/\partial x,\partial/\partial y)$ denotes the two-dimensional spatial gradient operator. This loss measures differences in local field variations along both spatial directions.

Based on these loss terms, three autoencoder configurations are considered: Baseline, Grad-guided, and PE-guided. Their respective training objectives are defined as:
\begin{equation}
    \mathcal{L}_{\mathrm{baseline}}^{\mathrm{AE}}
    =
    \mathcal{L}_{\mathrm{baseline}},
\end{equation}
\begin{equation}
    \mathcal{L}_{\mathrm{grad}}^{\mathrm{AE}}
    =
    \mathcal{L}_{\mathrm{baseline}}
    +
    \lambda_{\mathrm{grad}}^{\mathrm{AE}}
    \mathcal{L}_{\mathrm{grad}},
\end{equation}
\begin{equation}
    \mathcal{L}_{\mathrm{PE}}^{\mathrm{AE}}
    =
    \mathcal{L}_{\mathrm{baseline}}
    +
    \lambda_{\mathrm{PE}}^{\mathrm{AE}}
    \mathcal{L}_{\mathrm{PE}},
\end{equation}
where $\lambda_{\mathrm{Grad}}^{\mathrm{AE}}$ and $\lambda_{\mathrm{PE}}^{\mathrm{AE}}$ are weighting coefficients for the gradient and PE losses, respectively.

In the second stage, the pretrained encoder and decoder parameters are frozen, and the Transformer is trained to predict the temporal evolution of latent vectors. The prediction error in the latent space is quantified by
\begin{equation}
    \mathcal{L}_{\mathrm{latent}}
    =
    \frac{1}{d_z}
    \left\|
    \mathbf{z}_{t+1}
    -
    \hat{\mathbf{z}}_{t+1}
    \right\|_2^2,
\end{equation}
where $\mathbf{z}_{t+1}$ and $\hat{\mathbf{z}}_{t+1}$ denote the original and predicted latent vectors, respectively, and $d_z$ is the latent dimension. Using Eq.~\ref{predicted_decode}, the predicted latent vector $\hat{\mathbf{z}}_{t+1}$ is subsequently passed through the frozen decoder to obtain the predicted physical field $\hat{\mathbf{F}}_{t+1}$.

The Transformer in the Baseline model is trained using only the prediction error in the latent space, while the Grad-guided and PE-guided models additionally incorporate gradient and PE losses, respectively. The corresponding loss functions are expressed as 
\begin{equation}
    \mathcal{L}_{\mathrm{baseline}}^{\mathrm{TF}}
    =
    \mathcal{L}_{\mathrm{latent}},
\end{equation}
\begin{equation}
    \mathcal{L}_{\mathrm{grad}}^{\mathrm{TF}}
    =
    \mathcal{L}_{\mathrm{latent}}
    +
    \lambda_{\mathrm{grad}}^{\mathrm{TF}}
    \mathcal{L}_{\mathrm{grad}}
    (\mathbf{F}_{t+1},\hat{\mathbf{F}}_{t+1}),
\end{equation}
\begin{equation}
    \mathcal{L}_{\mathrm{PE}}^{\mathrm{TF}}
    =
    \mathcal{L}_{\mathrm{latent}}
    +
    \lambda_{\mathrm{PE}}^{\mathrm{TF}}
    \mathcal{L}_{\mathrm{PE}}
    (\mathbf{F}_{t+1},\hat{\mathbf{F}}_{t+1}),
\end{equation}
where $\lambda_{\mathrm{Grad}}^{\mathrm{TF}}$ and $\lambda_{\mathrm{PE}}^{\mathrm{TF}}$ are weighting coefficients for the gradient and PE losses, respectively.

\subsection{Implementation details}
\label{subsec:implementation}

All models are implemented in PyTorch and trained on an NVIDIA T1000 GPU with 8 GB of memory. Both turbulence cases use single-channel electrostatic-potential fields on a $64\times64$ spatial grid.

The convolutional autoencoder consists of an encoder and a decoder. The encoder employs two convolutional layers with 32 and 64 output channels, respectively. Both layers use a $4\times4$ kernel, a stride of 2, and a padding of 1. ReLU and Tanh activation functions are applied after the first and second convolutional layers, respectively. The resulting feature maps are flattened and mapped through a fully connected layer to obtain a 128-dimensional latent vector. The decoder consists of a fully connected layer followed by two transposed convolutional layers with 32 and 1 output channels, respectively. A ReLU activation is applied after the first transposed convolutional layer. The output activation is determined by the corresponding field normalization.

Temporal prediction is performed using a Transformer encoder operating on the latent vectors. Five consecutive latent vectors are used to predict the subsequent latent vector. The input vectors are projected into a higher-dimensional model space and supplemented with learnable positional embeddings. The Transformer output is subsequently mapped back to the latent space and passed through the pretrained decoder to reconstruct the predicted electrostatic-potential field. The detailed network configurations are summarized in Table~\ref{tab:implementation}.

Both two training stages employ the AdamW optimizer. The learning rates, weight decay coefficients, and batch size are specified in Table~\ref{tab:implementation}. Early stopping is applied based on validation performance, and gradient clipping with a maximum norm of 1.0 is used during Transformer training. The datasets are divided chronologically into training, validation, and test subsets to prevent temporal information leakage. The case-specific dataset configurations and training hyperparameters are summarized in Table~\ref{tab:implementation}.

\begin{table*}[!htbp]
\centering
\caption{Dataset configurations, network architectures, and training hyperparameters for the two plasma turbulence cases.}
\label{tab:implementation}
\scriptsize
\setlength{\tabcolsep}{7pt}
\renewcommand{\arraystretch}{1.15}
\begin{tabular}{lcc}
\toprule
Parameter & Hasegawa--Wakatani & Ion-acoustic \\
\midrule

\multicolumn{3}{c}{\textit{Dataset configuration}} \\
Total snapshots & 2800 & 2400 \\
Training snapshots & 2000 & 1752 \\
Validation snapshots & 500 & 438 \\
Test snapshots & 300 & 210 \\
Spatial resolution & $64\times64$ & $64\times64$ \\
Input channels & 1 & 1 \\

\midrule
\multicolumn{3}{c}{\textit{Network architecture}} \\
AE encoder channels & 32, 64 & 32, 64 \\
AE decoder channels & 32, 1 & 32, 1 \\
Convolution kernel size & $4\times4$ & $4\times4$ \\
Convolution stride & 2 & 2 \\
Convolution padding & 1 & 1 \\
Latent dimension & 128 & 128 \\
Transformer dimension & 256 & 256 \\
Attention heads & 16 & 8 \\
Transformer encoder layers & 5 & 3 \\
Feed-forward dimension & 256 & 256 \\
Input sequence length & 5 & 5 \\
Dropout rate & 0.10 & 0.05 \\

\midrule
\multicolumn{3}{c}{\textit{Optimization and training schedule}} \\
Optimizer & AdamW & AdamW \\
Batch size & 32 & 32 \\
Learning rate (AE) & $1.0\times10^{-4}$ & $1.0\times10^{-4}$ \\
Learning rate (TF) & $1.0\times10^{-4}$ & $1.0\times10^{-4}$ \\
Weight decay (AE) & $1.0\times10^{-5}$ & $1.0\times10^{-5}$ \\
Weight decay (TF) & $1.0\times10^{-4}$ & $1.0\times10^{-4}$ \\
Maximum AE epochs & 10000 & 10000 \\
Maximum TF epochs & 10000 & 10000 \\
Early stopping patience (AE) & 100 & 100 \\
Early stopping patience (TF) & 100 & 100 \\
Maximum gradient norm (TF) & 1.0 & 1.0 \\

\midrule
\multicolumn{3}{c}{\textit{Ordinal and gradient constraints}} \\
Sequences of length & 3, 5, 7 & 3, 5, 7 \\
Temperature (AE) & 0.1 & 0.1 \\
Temperature (TF) & 0.1 & 0.1 \\
PE weight (AE) & 2.0 & 0.15 \\
PE weight (TF) & 4.0 & 0.34 \\
Gradient weight (AE) & 1.0 & 0.12 \\
Gradient weight (TF) &2.0 & 0.45 \\

\bottomrule
\end{tabular}

\vspace{3pt}
\parbox{\linewidth}{
\footnotesize
\textit{Note:} AE and TF denote the autoencoder and Transformer, respectively. Dataset sizes are reported as snapshot counts. Training may terminate before the maximum number of epochs due to early stopping.
}
\end{table*}

\section{Results}
\label{3}

\subsection{Case 1: Hasegawa--Wakatani drift-wave turbulence}

We first consider the Hasegawa--Wakatani model, which describes resistive drift-wave turbulence in magnetized plasmas~\cite{Hasegawa1983}. The model captures the coupled evolution of plasma density and electrostatic-potential fluctuations, driven by background density gradients and mediated by nonlinear $E\times B$ advection. These interactions give rise to complex spatial structures and multiscale turbulent fluctuations. The HW model therefore provides a representative fluid description for evaluating the ability of the proposed framework to reconstruct turbulent fields and preserve their spatial and temporal characteristics during long-term prediction.

The normalized HW equations are given by
\begin{equation}
\frac{\partial n}{\partial t}
+
[\phi,n]
=
\alpha(\phi-n)
-
\kappa\frac{\partial\phi}{\partial y}
-
D_n\nabla^4 n,
\end{equation}
\begin{equation}
\frac{\partial\omega}{\partial t}
+
[\phi,\omega]
=
\alpha(\phi-n)
+
D_\omega\nabla^2\omega,
\qquad
\omega=\nabla^2\phi,
\end{equation}
where $n$ is the density fluctuation, $\phi$ is the electrostatic potential, and $\omega$ is the vorticity. The parameters $\alpha$ and $\kappa$ represent the adiabatic coupling and background density-gradient drive, respectively, while $D_n$ and $D_\omega$ are dissipation coefficients. The Poisson bracket is defined as
\begin{equation}
[\phi,f]
=
\frac{\partial\phi}{\partial x}
\frac{\partial f}{\partial y}
-
\frac{\partial\phi}{\partial y}
\frac{\partial f}{\partial x}.
\end{equation}
These equations describe the nonlinear advection of density and vorticity by the $E\times B$ flow, together with the resistive coupling between density and electrostatic potential.

The simulation data are obtained from the HW turbulence study reported in Ref~\cite{Khrabry2026HEAP}. The governing equations are solved in a two-dimensional periodic domain using BOUT++, with normalized parameters $\alpha=0.01$ and $\kappa=0.5$. The dissipation coefficients are set to $D_n=D_\omega=10^{-4}$. Following the initial instability growth and nonlinear transition, the system develops turbulent fluctuations with evolving vortical structures.

In the present study, we focus on the electrostatic-potential field $\phi$, which governs the perpendicular $E\times B$ flow and reflects the evolution of vortical structures. The dataset contains 4915 chronologically ordered snapshots on a $64\times64$ grid. Each snapshot is represented as a single-channel field, $\mathbf{x}_t\in\mathbb{R}^{1\times64\times64}$, for subsequent reconstruction and temporal prediction.

\subsubsection{Reconstruction quality and structural preservation}
We first use HW turbulence to evaluate the reconstruction of dominant spatial structures and the preservation of spatial-scale characteristics in the reconstructed electrostatic-potential fields. Here in the autoencoder reconstruction stage, the ordinal sequence length is fixed at \(m=3\). Appendix~\ref{app:reconstruction_errors} shows the spatial distributions of the reconstruction errors.

\begin{figure}[!ht]
    \centering
    \includegraphics[width=1.0\linewidth]{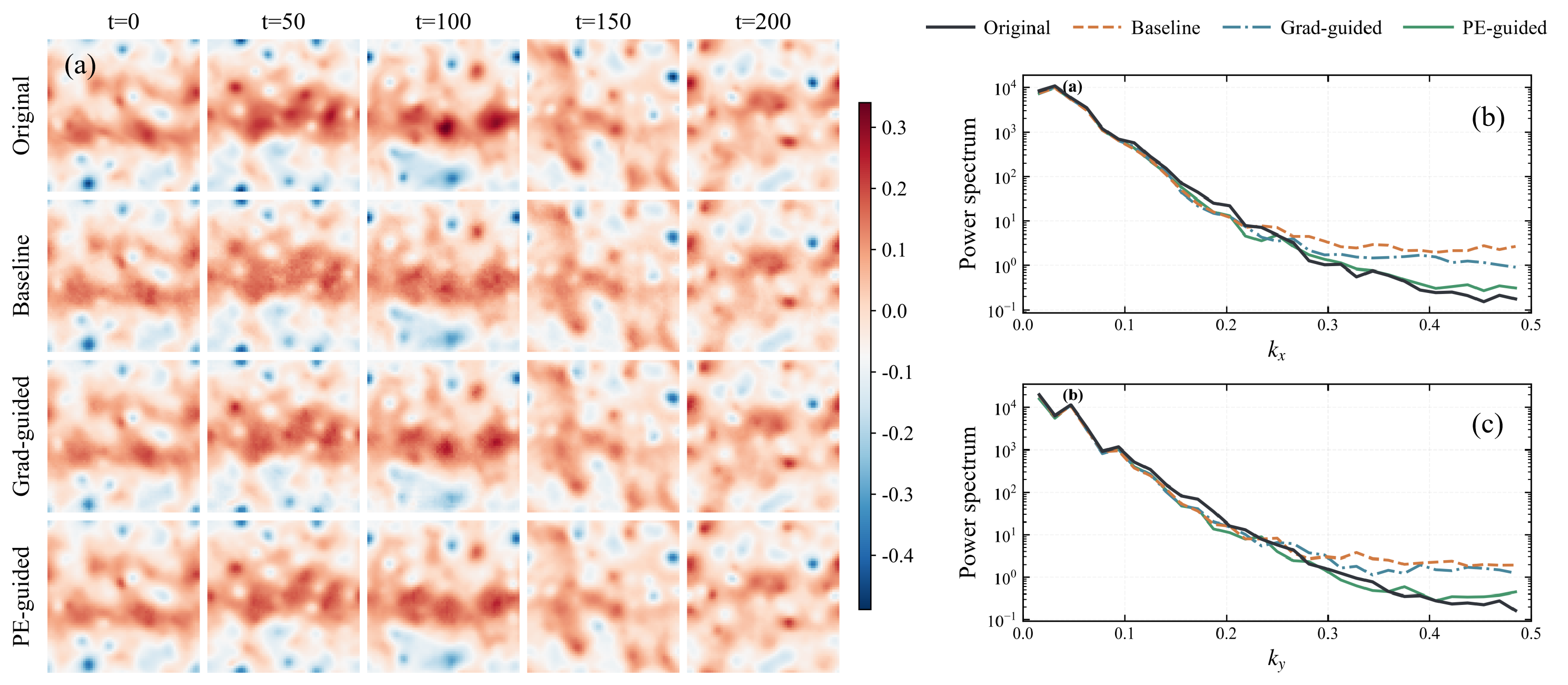}
    \caption{
        Comparison of the original and reconstructed electrostatic-potential
        fields and their directional power spectra for HW turbulence.
        The left panels (a) show the potential fields at five representative
        time steps ($t=0$, $50$, $100$, $150$, and $200$), with rows
        corresponding to the original fields and the reconstructions
        obtained using the Baseline, Grad-guided, and PE-guided
        autoencoders.
        The upper- and lower-right panels (b) and (c) show the corresponding
        one-dimensional power spectra along the $k_x$ and $k_y$
        directions at  \(t=100\).
    }
    \label{Fig08}
\end{figure}
As shown in Fig.~\ref{Fig08}(a), all three autoencoders successfully recover the dominant spatial structures and the overall distribution of potential fluctuations, and since these differences are not readily distinguishable from the fields alone, it is worth to examine the directional power spectra to quantitatively assess the preservation of spatial-scale characteristics. The spectra are defined in Appendix~\ref{app:jsd.1}.

In the $k_x$ spectrum, all three models reproduce the main low-wavenumber features, with larger differences at intermediate and high wavenumbers. The Baseline model overestimates spectral power, particularly above  $k_x\approx0.3$. The Grad-guided model reduces this overestimation, and the PE-guided model generally agrees more closely with the reference at high wavenumbers. The PE-guided model also shows closer agreement in the $k_y$ spectrum. These comparisons indicate that the spectral improvement obtained with PE-guided learning extends to both spatial directions in HW turbulence. Then, we next examine whether these improvements can be maintained during long-term autoregressive prediction.

\subsubsection{Preservation of local ordinal structure and temporal coherence}

Because turbulence is chaotic, even small prediction errors can cause the predicted electrostatic potential to evolve differently from the reference over long times. The spatial structure of the potential shapes the electric field that drives particle motion, and velocity correlations along particle trajectories influence turbulent particle transport. Capturing the spatial and temporal characteristics of the potential fluctuations is therefore an important goal of long-term turbulence prediction. Here, we focus on how the potential fluctuations are organized locally and how they decorrelate over time, and thus we assess how well the model captures these features by comparing temporal autocorrelation functions and permutation entropy distributions computed from the predicted and reference fields. 

The normalized temporal autocorrelation function of the electrostatic potential is defined as
\begin{equation}
    C_{\phi}(\tau)
    =
    \frac{
    \left\langle
    \delta\phi(x,y,t)
    \delta\phi(x,y,t+\tau)
    \right\rangle
    }{
    \sqrt{
    \left\langle\delta\phi^2(x,y,t)\right\rangle
    \left\langle\delta\phi^2(x,y,t+\tau)\right\rangle
    }
    },
    \label{eq:temporal_autocorrelation}
\end{equation}
where $\tau$ denotes the time lag and
\begin{equation}
    \delta\phi(x,y,t)
    =
    \phi(x,y,t)-\overline{\phi}(x,y),
    \label{eq:temporal_autocorrelation2}
\end{equation}
is the potential fluctuation relative to its temporal mean at each spatial location. Here, $\overline{\phi}(x,y)$ denotes the temporal average at the corresponding grid point, and $\langle\cdot\rangle$ represents averaging over the spatial domain and the available time pairs at a given time lag, and the normalization gives $C_{\phi}(0)=1$.

\begin{figure}[!ht]
    \centering
    \includegraphics[width=0.6\linewidth]{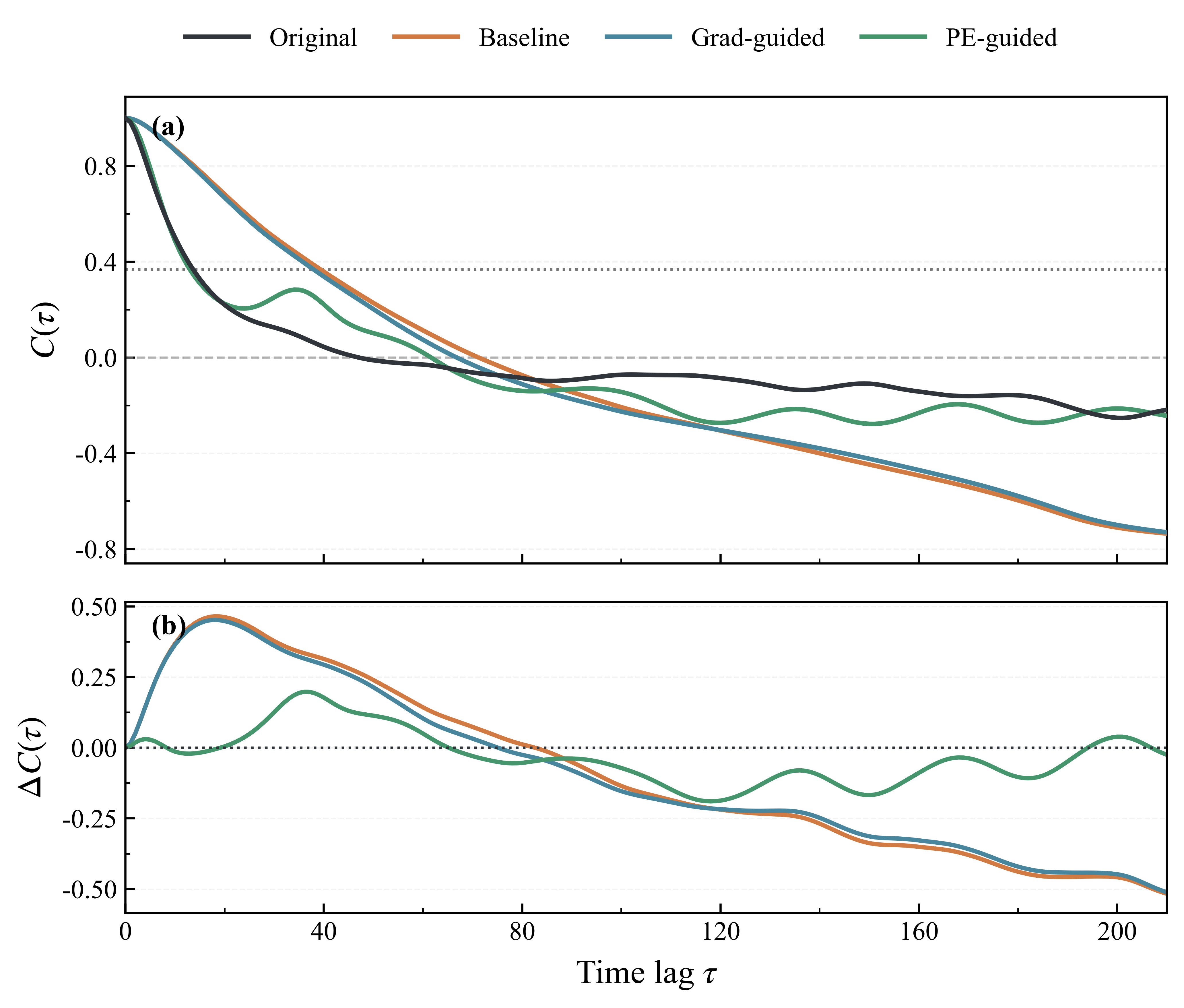}
    \caption{
        Temporal autocorrelation characteristics of the original
        and predicted HW electrostatic-potential fields.
        (a) Normalized temporal autocorrelation functions
        $C_{\phi}(\tau)$, with the dotted horizontal line indicating
        the $1/e$ reference level.
        (b) Deviations of the predicted autocorrelation functions
        from the original $\Delta C_{\phi}(\tau)$, with the dotted
        horizontal line indicating zero difference.
    }
    \label{Fig10}
\end{figure}

Figure~\ref{Fig10}(a) compares the temporal autocorrelation functions of the reference and predicted fields. We define the characteristic decorrelation time $\tau_d$ as the lag at which $C_{\phi}(\tau)$ first crosses $1/e$ from above. The reference and PE-guided fields give $\tau_d=13.65$ and $13$, respectively. Both the Baseline and Grad-guided models yield $\tau_d\approx40$. The 300-snapshot test sequence (Table~\ref{tab:implementation}) spans approximately $22\tau_d$ and thus can show the long time evolution of turbulence. The PE-guided curve lies above the reference at some short lags and follows it more closely at intermediate and long lags. At the largest lags, the Baseline and Grad-guided models substantially underestimate $C_{\phi}(\tau)$.

To further quantify these differences, Fig.~\ref{Fig10}(b) shows the deviation of each predicted autocorrelation function from the original, which is defined as $\Delta C_{\phi}(\tau)=C_{\phi,\mathrm{model}}(\tau)-C_{\phi,\mathrm{ref}}(\tau)$. Here, \(C_{\phi,\mathrm{model}}\) and \(C_{\phi,\mathrm{ref}}\) denote the autocorrelation functions of the predicted and reference fields. The Baseline and Grad-guided models exhibit increasingly negative deviations at longer time lags, whereas the PE-guided model generally maintains smaller deviations and better reproduces the temporal correlation evolution of the reference field. Together with the improved decorrelation time, these results demonstrate the effectiveness of ordinal constraints in preserving temporal correlation characteristics across different time scales.

The decorrelation shown in Fig.~\ref{Fig10}(a) is relevant to cross-field particle transport because electrostatic potential fluctuations drive $E\times B$ motion. In a uniform magnetic field, a potential mode $\delta\phi_{\mathbf{k}}$ produces a drift velocity $\delta\mathbf{v}_{E,\mathbf{k}} = -i(\mathbf{k}\times\mathbf{B})\,\delta\phi_{\mathbf{k}}/B^2$. The Taylor--Kubo relation connects velocity fluctuations to particle diffusion. For statistically stationary Lagrangian velocity fluctuations with a convergent autocorrelation integral, the long-time diffusivity along $x$ is
\begin{equation}
    D_x = \int_0^\infty
    \left\langle \delta v_x(0)\delta v_x(\tau) \right\rangle_{\mathrm{L}}
    \,d\tau,
    \label{eq:taylor_kubo}
\end{equation}
where $\langle\cdot\rangle_{\mathrm{L}}$ denotes an average over particle trajectories. Thus, diffusion depends on the strength of the velocity fluctuations and on how long they remain correlated along these trajectories. The closer agreement in $C_\phi(\tau)$ for the PE-guided model indicates that it better captures how the potential fluctuations decorrelate at fixed spatial locations and thus can reproduce a similar transport.

\begin{figure}[!ht]
    \centering
    \includegraphics[width=0.9\linewidth]{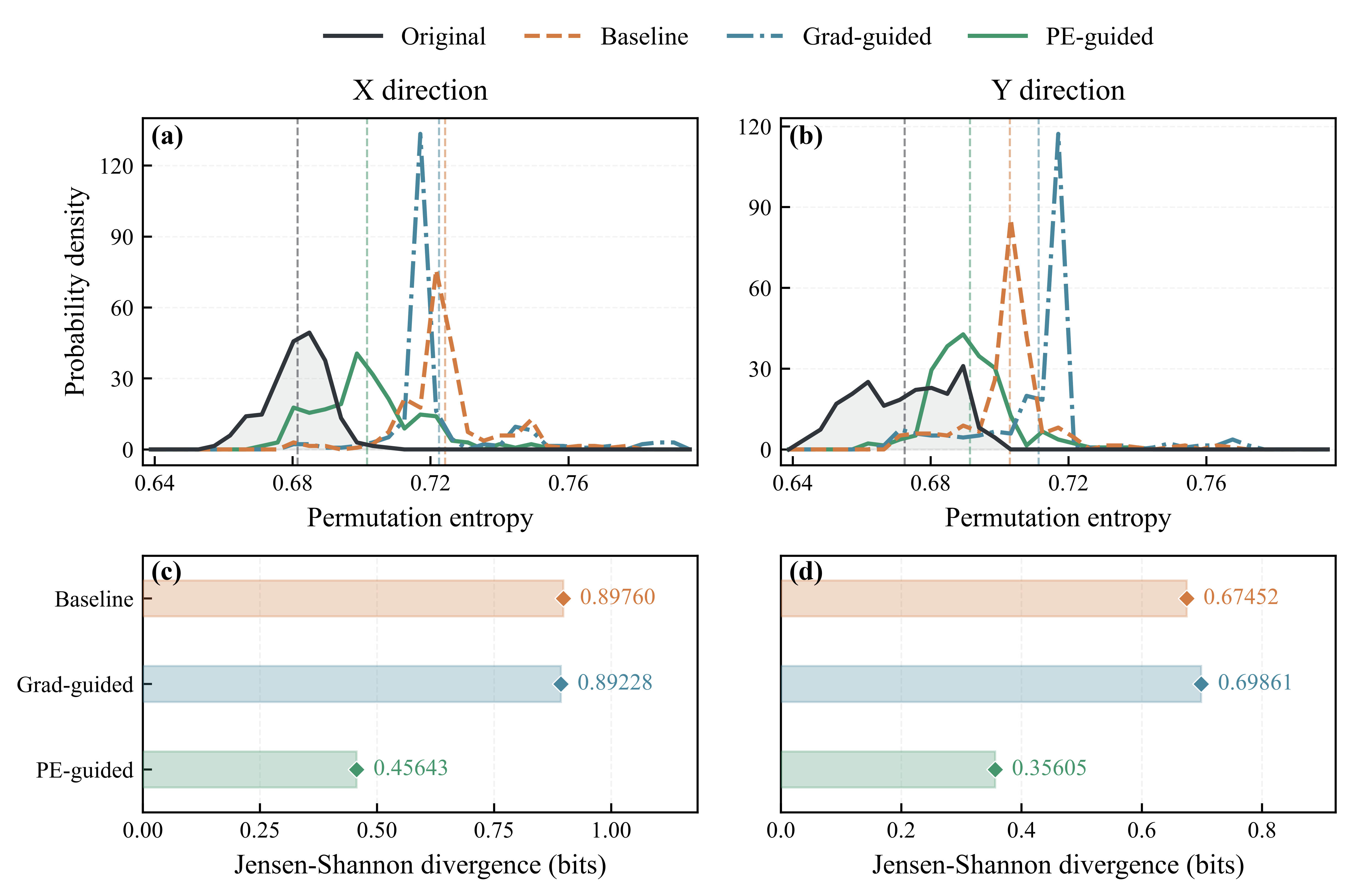}
    \caption{
        Permutation entropy statistics of the original and predicted
        HW fields over the autoregressive prediction interval.
        Panels (a) and (b) show the probability density distributions
        of PE along the $x$ and $y$ directions, respectively.
        Panels (c) and (d) show the corresponding JSD relative to the original fields.
    }
    \label{Fig09}
\end{figure}

Better preservation of the local spatial structure of the potential may help explain the closer agreement in $C_{\phi}(\tau)$ obtained with the PE-guided model. In HW turbulence, the potential gradients set the $E\times B$ flow that advects density and vorticity fluctuations, linking the spatial structure of the potential to its subsequent evolution. To assess how well the PE constraint preserves the complexity of local spatial patterns, we compare the PE distributions of the predicted and reference fields over the test set (Fig.~\ref{Fig09}).

For each snapshot, we compute PE separately along the $x$ and $y$ directions, then we use the Jensen--Shannon divergence (JSD) to compare each predicted PE distribution with its reference counterpart, with smaller values indicating closer agreement (Appendix~\ref{app:jsd.2}).

As shown in Figs.~\ref{Fig09}(a) and (b), the Baseline and Grad-guided PE distributions shift toward higher values in both directions. Along $x$, both models yield JSDs close to 0.90, while the PE-guided model yields 0.456,
a reduction of 49.1\% relative to the Baseline [Fig.~\ref{Fig09}(c)].
Along $y$, the Baseline and Grad-guided JSDs range from 0.675 to 0.699,
and the PE-guided model yields 0.356, a reduction of 47.2\% relative
to the Baseline [Fig.~\ref{Fig09}(d)]. 

These results show that the PE-guided model better preserves the distribution of local spatial ordinal complexity during long-term prediction. This improved preservation of local spatial structure may help explain why the model more closely reproduces the reference $C_{\phi}(\tau)$, which characterizes the temporal correlations of potential fluctuations relevant to cross-field particle transport. We next examine how well the PE-guided model preserves turbulent structures at different spatial scales. At fixed grid spacing, varying the ordinal sequence length m changes the spatial extent of the patterns used in the PE constraint. We therefore compare the directional power spectra of the predicted potential fields with the reference spectra to assess how the choice of $m$ affects agreement across wavenumbers.

\subsubsection{Ordinal-sequence-length effects on multiscale spectral preservation}


For HW turbulence, we evaluate the directional power spectra at the 100th autoregressive prediction step for \(m\) = 3, 5, and 7 as an example. According to the \(m\) chosen, with the normalized grid spacings $\Delta x=\Delta y=1$, the wavenumber ranges can be divided into \(K_{\mathrm{low}}=[1/7,1/5)\), \(K_{\mathrm{mid}}=[1/5,1/3)\), and \(K_{\mathrm{high}}=[1/3,1/2]\), which are corresponding to low-, intermediate-, and high-wavenumber regions respectively.
We use the same bands for all three values of $m$ and assess agreement with the reference separately for $k_x$ and $k_y$ spectra.

\begin{figure}[!ht]
    \centering
    \includegraphics[width=0.9\linewidth]{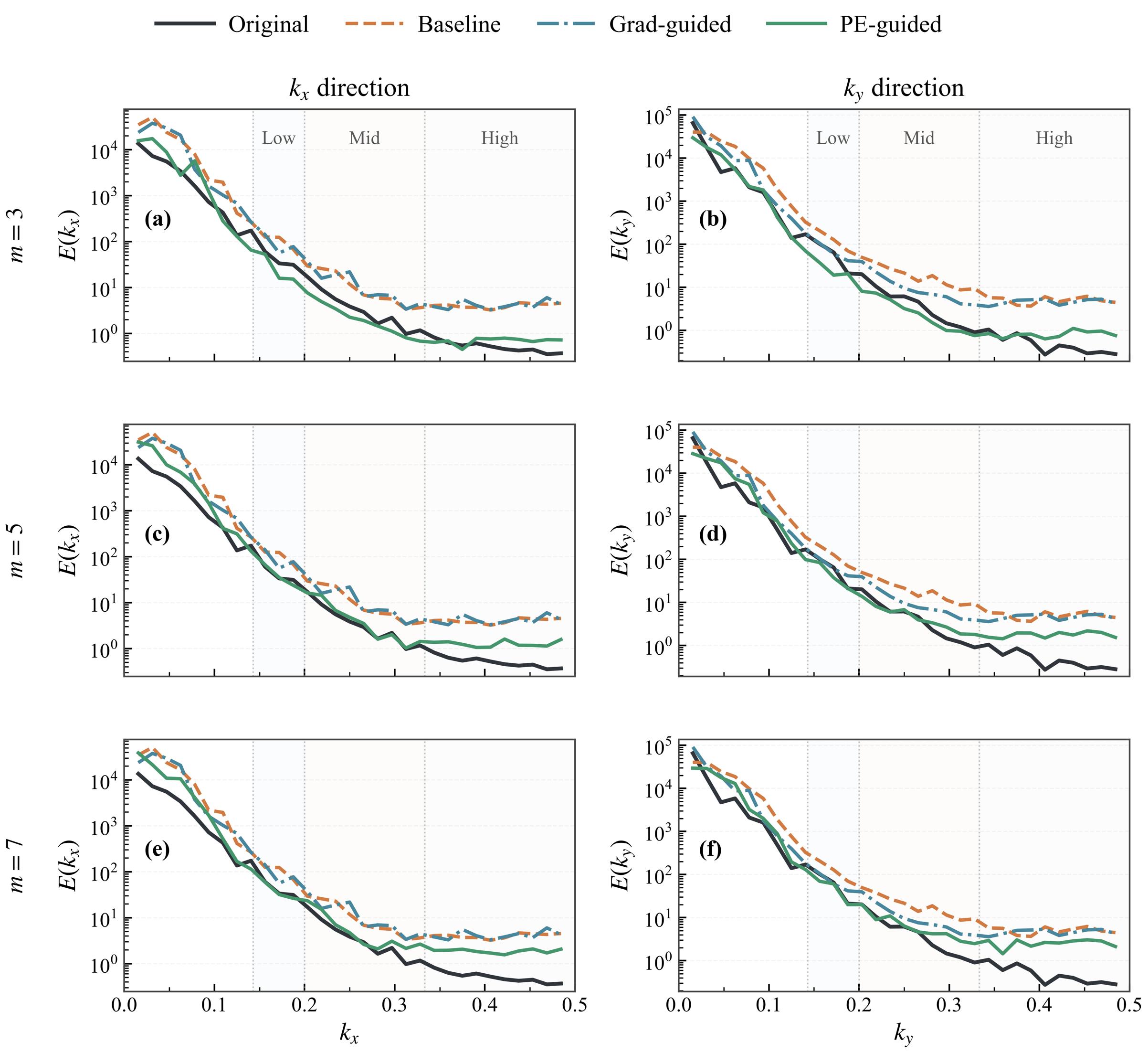}
    \caption{
        Directional power spectra of the original and predicted
        HW electrostatic-potential fields at the 100th
        autoregressive prediction step for different PE ordinal
        sequence lengths.
        Rows correspond to $m=3$, $5$, and $7$, while the left
        and right columns show the spectra along the $k_x$ and
        $k_y$ directions, respectively.
        The shaded regions indicate the low-, intermediate-,
        and high-wavenumber ranges.
    }
    \label{Fig11}
\end{figure}

Figure~\ref{Fig11} compares the directional power spectra of the original and predicted HW fields for the three ordinal sequence lengths. Across all configurations, the Baseline model exhibits noticeable spectral overestimation, particularly in the intermediate- and high-wavenumber ranges. The Grad-guided model partially reduces these discrepancies but still deviates from the original spectra. In comparison, the PE-guided models generally provide closer agreement with the reference spectra in both directions.

To quantify the spectral discrepancies across different spatial scales, we calculate the mean absolute spectral deviation (MAE) in three wavenumber regions: low, intermediate, and high wavenumbers. The relative spectral deviation at each wavenumber is defined as
\begin{equation}
    R_{\mathrm{dB}}(k)
    =
    10\log_{10}
    \left[
    \frac{S_{\mathrm{pred}}(k)}
    {S_{\mathrm{orig}}(k)}
    \right],
\end{equation}
where $S_{\mathrm{pred}}(k)$ and $S_{\mathrm{orig}}(k)$ denote the predicted and original power spectra, respectively. The regional MAE is then defined as
\begin{equation}
    \mathrm{MAE}_{R}
    =
    \frac{1}{N_R}
    \sum_{k\in K_R}
    \left|R_{\mathrm{dB}}(k)\right|,
\end{equation}
where $K_R$ denotes the set of wavenumbers, and $N_R$ is the number of them. A smaller $\mathrm{MAE}_R$ indicates better agreement with the original spectrum. The evaluation is performed independently along the two spatial directions.

\begin{table}[ht!]
    \centering
    \caption{
        Mean absolute directional power-spectrum deviations
        and relative improvements over the Baseline model
        for HW long-term prediction at the 100th autoregressive step.
    }
    \label{Tab04}

    \definecolor{pegreen}{RGB}{220,235,222}
    \definecolor{peorange}{RGB}{242,231,215}
    \definecolor{peblue}{RGB}{220,232,241}
    \definecolor{bestgreen}{RGB}{38,130,62}
    \definecolor{negred}{RGB}{200,65,65}

    \renewcommand{\arraystretch}{1.25}
    \setlength{\tabcolsep}{3.5pt}

    \resizebox{\linewidth}{!}{
    \begin{tabular}{cc*{9}{c}}
        \toprule

        \multirow{2}{*}{Target}
        & \multirow{2}{*}{Direction}
        & \multicolumn{5}{c}{Mean absolute spectral deviation (dB)}
        & \multicolumn{4}{c}{Relative improvement over Baseline (\%)} \\

        \cmidrule(lr){3-7}
        \cmidrule(lr){8-11}

        &
        & Baseline
        & Grad-guided
        & PE ($m=3$)
        & PE ($m=5$)
        & PE ($m=7$)
        & Grad-guided
        & PE ($m=3$)
        & PE ($m=5$)
        & PE ($m=7$) \\

        \midrule

        High-k & $k_x$
        & 9.05 & 9.19
        & \cellcolor{pegreen}\textcolor{bestgreen}{\textbf{1.76}}
        & 4.02
        & 5.72
        & \textcolor{negred}{-1.5}
        & \cellcolor{pegreen}+80.6
        & +55.5
        & +36.7 \\

        High-k & $k_y$
        & 10.36 & 10.01
        & \cellcolor{pegreen}\textcolor{bestgreen}{\textbf{2.73}}
        & 5.87
        & 7.39
        & +3.4
        & \cellcolor{pegreen}+73.7
        & +43.4
        & +28.7 \\

        \midrule

        Mid-k & $k_x$
        & 4.61 & 4.92
        & 2.13
        & \cellcolor{peorange}\textcolor{bestgreen}{\textbf{0.71}}
        & 1.72
        & \textcolor{negred}{-6.7}
        & +53.8
        & \cellcolor{peorange}+84.6
        & +62.7 \\

        Mid-k & $k_y$
        & 6.99 & 4.06
        & 1.87
        & \cellcolor{peorange}\textcolor{bestgreen}{\textbf{1.48}}
        & 2.09
        & +41.9
        & +73.2
        & \cellcolor{peorange}+78.9
        & +70.1 \\

        \midrule

        Low-k & $k_x$
        & 4.08 & 3.29
        & 2.31
        & 0.61
        & \cellcolor{peblue}\textcolor{bestgreen}{\textbf{0.34}}
        & +19.2
        & +43.4
        & +85.1
        & \cellcolor{peblue}+91.6 \\

        Low-k & $k_y$
        & 3.74 & 1.14
        & 3.25
        & 1.07
        & \cellcolor{peblue}\textcolor{bestgreen}{\textbf{0.73}}
        & +69.6
        & +13.2
        & +71.4
        & \cellcolor{peblue}+80.4 \\

        \bottomrule
    \end{tabular}
    }

    \vspace{3pt}

    \begin{minipage}{\linewidth}
        \footnotesize
        \textit{Note:}
        Smaller deviations indicate better spectral agreement
        with the original fields.
        Relative improvements are calculated with respect to
        the Baseline model.
        Shaded cells highlight the PE ordinal sequence length
        associated with the best-performing model in each
        wavenumber region.
        Bold values indicate the smallest deviation among
        the three PE-guided models.
    \end{minipage}

\end{table}
Table~\ref{Tab04} summarizes the mean absolute spectral deviations in the three wavenumber regions along $k_x$ and $k_y$, together with the relative improvements over the Baseline model. A clear scale-dependent relationship is observed. In the high-wavenumber region, $m=3$ achieves the smallest deviations among the PE-guided models, with values of 1.76 and 2.73 dB along $k_x$ and $k_y$. In the intermediate-wavenumber region, $m=5$ provides the best agreement, reducing the deviations to 0.71 and 1.48 dB. In contrast, $m=7$ achieves the smallest deviations in the low-wavenumber region, at 0.34 and 0.73 dB along the two directions. The corresponding improvements over the Baseline model reach 80.6\% and 73.7\% for $m=3$, 84.6\% and 78.9\% for $m=5$, and 91.6\% and 80.4\% for $m=7$, respectively.

These results reveal a scale-dependent relationship between the ordinal sequence length and spectral preservation in HW turbulence. For HW predictions, shorter ordinal sequences yield closer agreement with the reference spectra at high wavenumbers, and longer sequences give better agreement at lower wavenumbers. This trend may reflect how $m$ changes the spatial extent of the ordinal patterns used in the PE constraint. In HW turbulence, background density-gradient-driven drift waves evolve through nonlinear interactions and $E\times B$ advection, producing fluctuations across multiple spatial scales. These results suggest that \(m\) can be chosen to improve spectral agreement over the wavenumber range of interest.

Overall, the HW results demonstrate that the PE-guided framework improves the preservation of temporal correlation characteristics, local ordinal statistics, and spatial-scale distributions during reconstruction and long-term prediction. To test whether the benefits of PE guidance observed in HW turbulence extend to a kinetic regime, we repeat the reconstruction and long-term prediction analyses using ion-acoustic turbulence data from particle-in-cell simulations.

\subsection{Case 2: Ion-acoustic turbulence}

IAT is characterized by nonlinear electrostatic fluctuations associated with ion-acoustic waves, which can be excited by the relative drift between electrons and ions in current-carrying plasmas~\cite{lesur2014nonlinear,liu2024two}. Through nonlinear wave interactions, these fluctuations evolve into complex spatial structures and intermittent turbulent activity. Unlike the fluid-based description of HW drift-wave turbulence, the PIC-based IAT simulation captures the kinetic evolution of plasma particles, providing a complementary test of the proposed framework under a distinct turbulence regime.

The physical parameters are adopted from the long-term PIC simulation of collisionless current-carrying plasmas reported in Ref.~\cite{chen2024intermittency}. Specifically, a homogeneous plasma is initialized with a helium-to-electron mass ratio of $m_{\mathrm{He}}/m_e=4\times1836$, a number density of $n_0=10^{16}\,\mathrm{m}^{-3}$, and equal electron and ion temperatures of $T_e=T_i=7.0\,\mathrm{eV}$. The initial electron drift velocity is set to $v_{D,0}=1.56\times10^6\,\mathrm{m/s}$ along the $x$-direction. Periodic boundary conditions are imposed on a computational domain of length $L=800\Delta x$, where $\Delta x=\lambda_{De}/3$ is the spatial grid spacing and $\lambda_{De}$ denotes the electron Debye length. A constant external electric field of $E_x=10.0\,\mathrm{V/m}$ is applied to sustain the current-driven plasma system.

\subsubsection{Reconstruction quality and structural preservation}

\begin{figure}[htbp]
\centering
\includegraphics[width=1.0\linewidth]{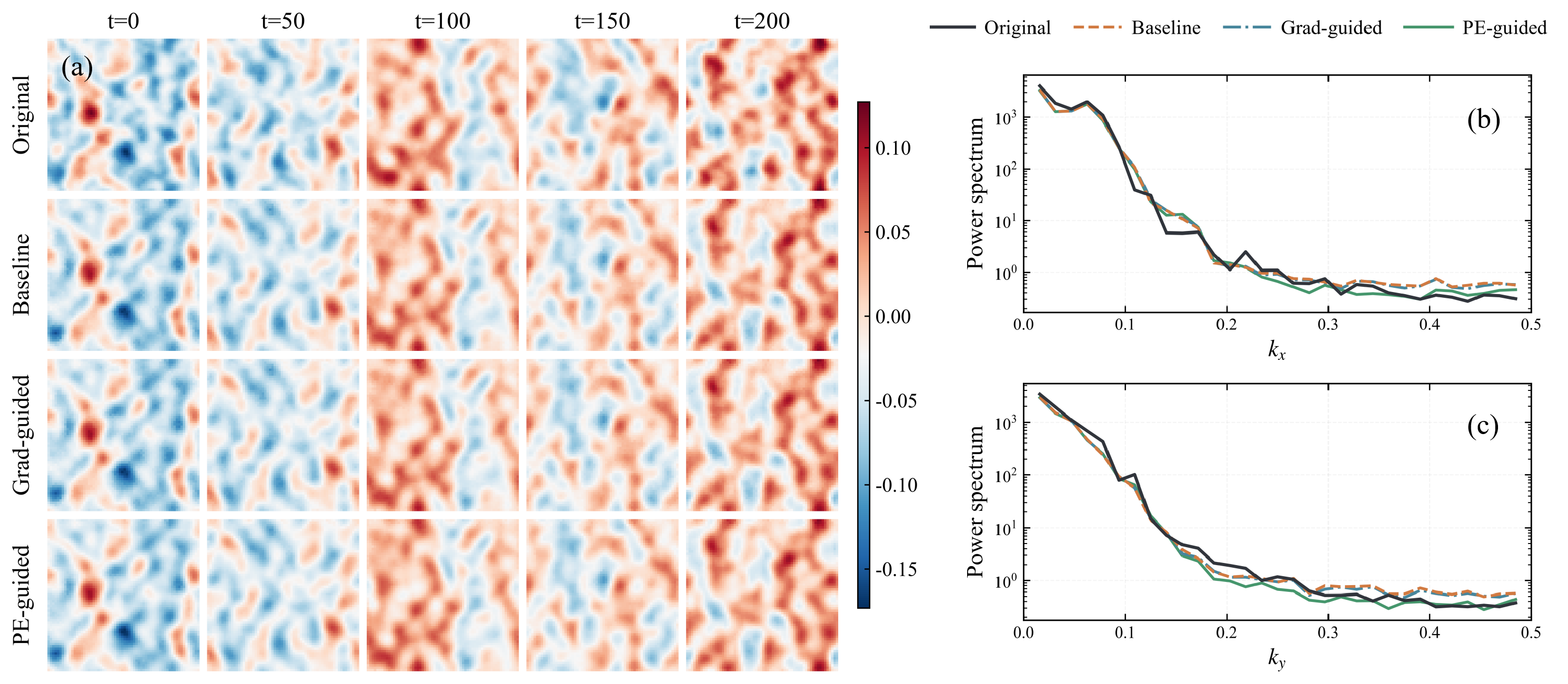}
\caption{
Comparison of IAT electrostatic-potential reconstruction in physical and wavenumber spaces.
Left: Original and reconstructed electrostatic-potential fields at five representative time steps.
Right: Corresponding one-dimensional power spectra along the $x$ and $y$ directions at $t=100$.
}
\label{Fig03}
\end{figure}

We firstly evaluate the reconstruction performance of the three autoencoders using IAT simulation data. Figure~\ref{Fig03} compares the original and reconstructed electrostatic-potential fields at five representative time steps, together with their directional power spectra at $t=100$. Appendix~\ref{app:reconstruction_errors} shows the spatial distributions of the reconstruction errors.

As shown in Fig.~\ref{Fig03}, all three models reproduce the overall spectral distributions reasonably well, with good agreement at low wavenumbers. Moreover, the PE-guided model shows the closest agreement at intermediate and high wavenumbers, consistent with the trend observed in HW turbulence. Then, we next assess how well the models reproduce the temporal autocorrelation of the IAT potential fluctuations during long-term autoregressive prediction.


\subsubsection{Preservation of local ordinal structure and temporal coherence}

Following the same evaluation procedure as in the HW case, we examine the temporal autocorrelation functions and the probability distributions of permutation entropy for the predicted electrostatic-potential fields. 

\begin{figure}[!ht]
    \centering
    \includegraphics[width=0.6\linewidth]{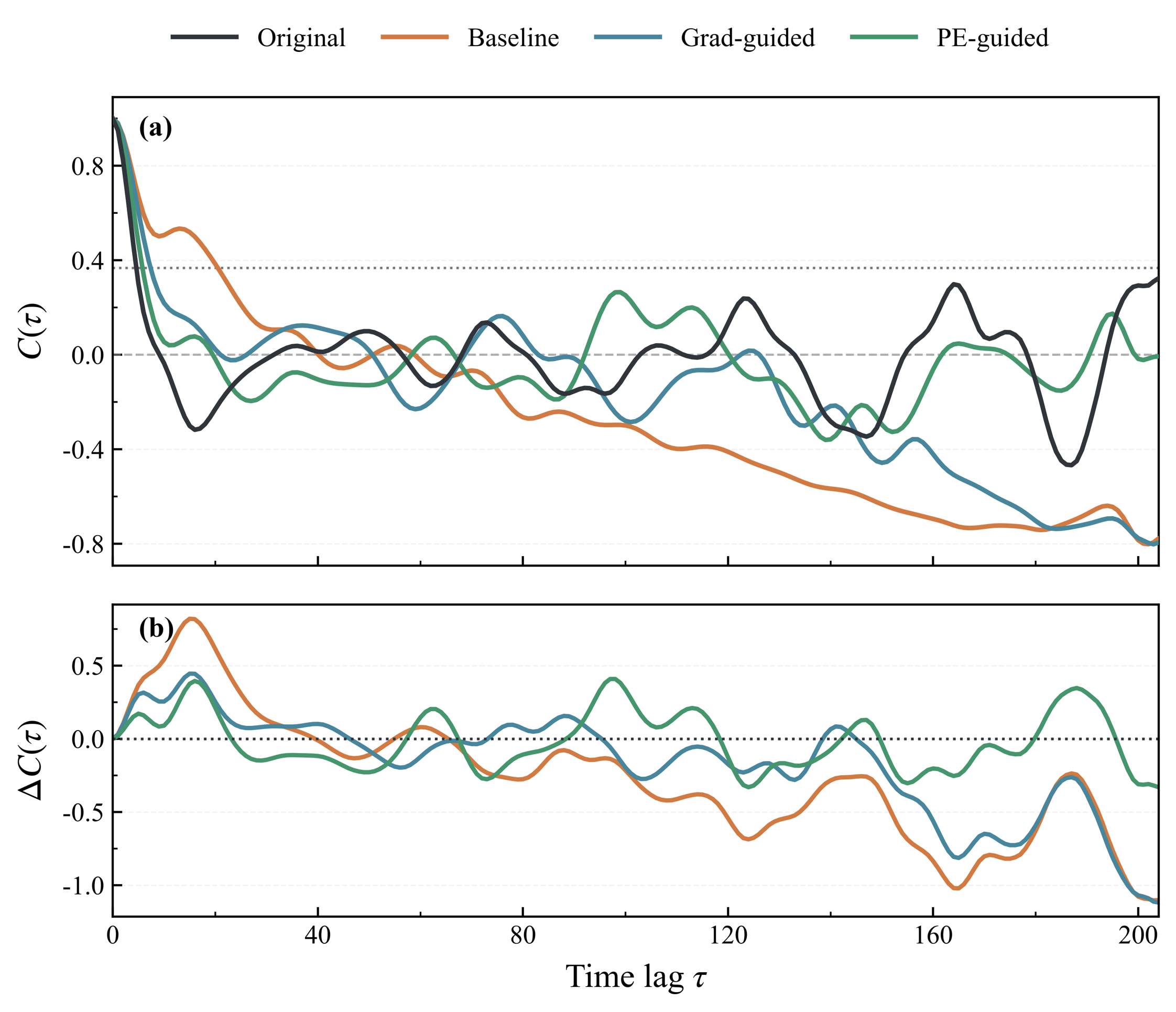}
    \caption{
        Temporal autocorrelation characteristics of the original and predicted IAT electrostatic-potential fields.
        (a) Normalized temporal autocorrelation functions $C_{\phi}(\tau)$, with the dotted horizontal line indicating the $1/e$ reference level.
        (b) Deviations of the predicted autocorrelation functions from the original, $\Delta C_{\phi}(\tau)$, with the dotted horizontal line indicating zero difference.
    }
    \label{Fig05}
\end{figure}

Figure~\ref{Fig05}(a) compares the temporal autocorrelation functions of the original and predicted potential fields. The original field exhibits rapid initial decorrelation, followed by oscillatory variations around zero at longer time lags. The decorrelation times, defined by the first crossing of the $1/e$ threshold, are approximately 4.6, 20.8, 7.3, and 5.8 frames for the Original, Baseline, Grad-guided, and PE-guided models, respectively. Both guided models substantially reduce the overestimation of the decorrelation time observed in the Baseline model, with the PE-guided model providing a further improvement over the Grad-guided model. At longer lags, the Baseline and Grad-guided autocorrelation curves develop a pronounced negative bias. The PE-guided curve more closely follows the reference oscillations around zero.

Figure~\ref{Fig05}(b) shows the deviations of the predicted autocorrelation functions from the reference. The Baseline and Grad-guided models exhibit increasingly negative deviations at longer time lags, reaching approximately $-1$, whereas the PE-guided model generally remains closer to zero, despite some residual discrepancies.

\begin{figure}[!ht]
    \centering
    \includegraphics[width=0.9\linewidth]{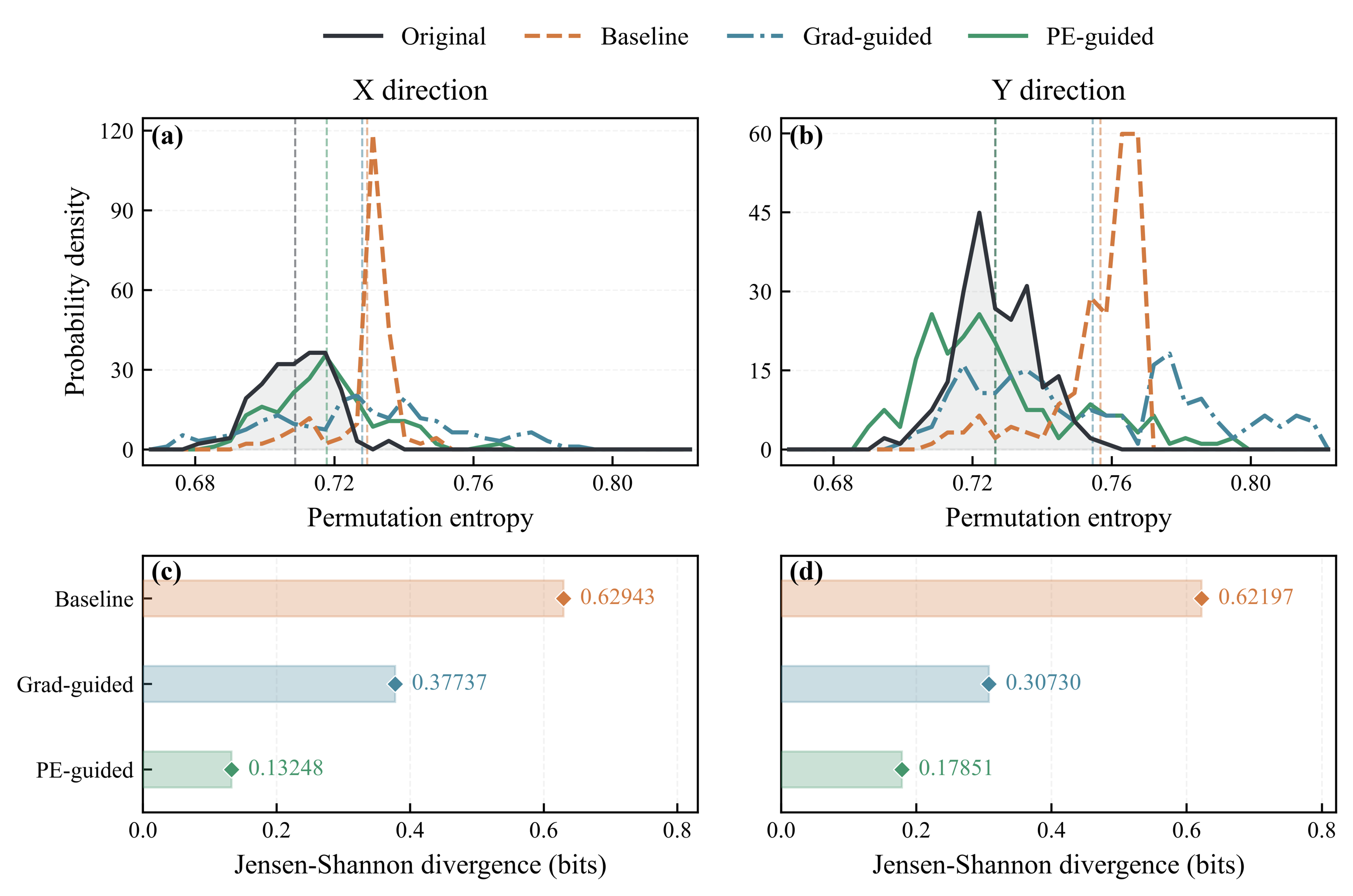}
    \caption{
        Permutation entropy statistics of the original and predicted IAT fields over the entire autoregressive prediction interval.
        Panels (a) and (b) show the probability density distributions of PE along the $x$ and $y$ directions, respectively, with vertical dashed lines indicating the corresponding mean PE values.
        Panels (c) and (d) show the corresponding Jensen--Shannon divergences relative to the original fields.
    }
    \label{Fig04}
\end{figure}

Figures~\ref{Fig04}(a) and (b) show the probability density distributions of PE along the $x$ and $y$ directions. Along \(x\), the reference PE distribution is concentrated between 0.70 and 0.72. The Baseline distribution has a sharp peak near 0.73, and the Grad-guided model produces a broader distribution. The PE-guided model more closely matches the reference PE distributions in both directions. Similar differences are observed along the $y$ direction, where the PE-guided model provides closer agreement with the original distribution than the other two models.

The corresponding JSDs, shown in Figs.~\ref{Fig04}(c) and (d), further quantify these differences. The Grad-guided model reduces the JSD relative to the Baseline in both directions. Furthermore, with PE guidance, the JSD decreases further to 0.132 along x and 0.179 along y, corresponding to reductions of 79.0\% and 71.3\% relative to the Baseline, respectively.

In IAT, the PE-guided model more closely reproduces both the reference PE distributions and the temporal autocorrelation. We next examine how the choice of ordinal sequence length affects spectral agreement across wavenumbers in IAT and compare this dependence with that observed in HW turbulence.

\subsubsection{Effects of ordinal sequence length on multiscale spectral preservation}
Following the evaluation procedure established for the HW case, the spectra are also examined independently along the $k_x$ and $k_y$ directions over the low-, intermediate-, and high-wavenumber regions.

\begin{figure}[!ht]
    \centering
    \includegraphics[width=0.8\linewidth]{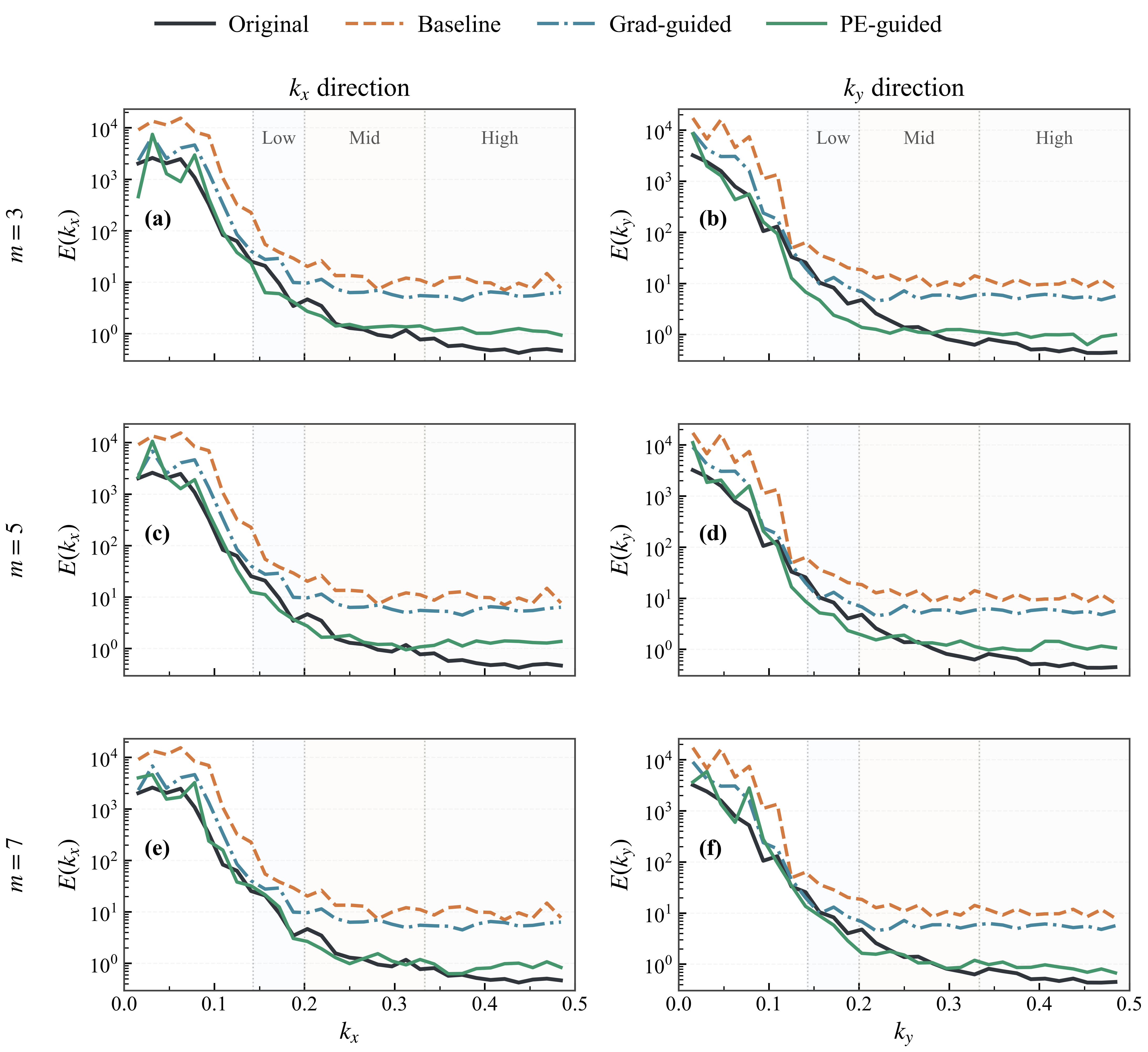}
    \caption{
        Directional power spectra of the original and predicted
        IAT electrostatic-potential fields at the 100th
        autoregressive prediction step for different PE embedding
        dimensions.
        Rows correspond to $m=3$, $5$, and $7$, while the left
        and right columns show the spectra along the $k_x$ and
        $k_y$ directions, respectively.
        The shaded regions indicate the low-, intermediate-,
        and high-wavenumber ranges.
    }
    \label{Fig06}
\end{figure}
Figure~\ref{Fig06} compares the directional power spectra of the reference and predicted IAT fields, including PE-guided predictions for three ordinal sequence lengths. As in the HW case, the Baseline model substantially overestimates spectral power at intermediate and high wavenumbers. The Grad-guided model partially reduces this overestimation, and the PE-guided models generally agree more closely with the reference spectra in both directions.

\begin{table}[!ht]
    \centering
    \caption{
        Mean absolute directional power-spectrum deviations
        and relative improvements over the Baseline model
        for IAT long-term prediction at the 100th autoregressive step.
    }
    \label{Tab02}

    \definecolor{pegreen}{RGB}{220,235,222}
    \definecolor{peorange}{RGB}{242,231,215}
    \definecolor{peblue}{RGB}{220,232,241}
    \definecolor{bestgreen}{RGB}{38,130,62}

    \renewcommand{\arraystretch}{1.25}
    \setlength{\tabcolsep}{3.5pt}

    \resizebox{\linewidth}{!}{
    \begin{tabular}{cc*{9}{c}}
        \toprule

        \multirow{2}{*}{Target}
        & \multirow{2}{*}{Direction}
        & \multicolumn{5}{c}{Mean absolute spectral deviation (dB)}
        & \multicolumn{4}{c}{Relative improvement over Baseline (\%)} \\

        \cmidrule(lr){3-7}
        \cmidrule(lr){8-11}

        & 
        & Baseline
        & Grad-guided
        & PE ($m=3$)
        & PE ($m=5$)
        & PE ($m=7$)
        & Grad-guided
        & PE ($m=3$)
        & PE ($m=5$)
        & PE ($m=7$) \\

        \midrule

        High-k & $k_x$
        & 12.67 & 10.30
        & \cellcolor{pegreen}3.29
        & 3.96
        & \textcolor{bestgreen}{\textbf{2.05}}
        & +18.7
        & \cellcolor{pegreen}+74.1
        & +68.7
        & +83.8 \\

        High-k & $k_y$
        & 12.67 & 10.12
        & \cellcolor{pegreen}2.42
        & 3.12
        & \textcolor{bestgreen}{\textbf{1.98}}
        & +20.2
        & \cellcolor{pegreen}+80.9
        & +75.4
        & +84.3 \\

        \midrule

        Mid-k & $k_x$
        & 9.57 & 6.77
        & 1.42
        & \cellcolor{peorange}\textcolor{bestgreen}{\textbf{1.40}}
        & 1.46
        & +29.3
        & +85.2
        & \cellcolor{peorange}+85.4
        & +84.8 \\

        Mid-k & $k_y$
        & 9.50 & 6.13
        & 2.13
        & \cellcolor{peorange}1.83
        & \textcolor{bestgreen}{\textbf{1.38}}
        & +35.5
        & +77.6
        & \cellcolor{peorange}+80.7
        & +85.5 \\

        \midrule

        Low-k & $k_x$
        & 6.52 & 3.57
        & 2.67
        & 1.76
        & \cellcolor{peblue}\textcolor{bestgreen}{\textbf{0.63}}
        & +45.2
        & +59.1
        & +73.0
        & \cellcolor{peblue}+90.4 \\

        Low-k & $k_y$
        & 5.94 & 1.83
        & 4.01
        & 2.59
        & \cellcolor{peblue}\textcolor{bestgreen}{\textbf{1.23}}
        & +69.2
        & +32.5
        & +56.3
        & \cellcolor{peblue}+79.3 \\

        \bottomrule
    \end{tabular}
    }

    \vspace{3pt}
    \begin{minipage}{\linewidth}
        \footnotesize
        \textit{Note:}
        Smaller deviations indicate better spectral agreement
        with the original fields.
        Relative improvements are calculated with respect to
        the Baseline model.
        Shaded cells indicate the Ordinal sequence length associated
        with each reference wavenumber region.
        Bold values indicate the smallest deviation among
        the three PE-guided models.
    \end{minipage}

\end{table}

To quantify these differences, Table~\ref{Tab02} summarizes the mean absolute spectral deviations in the three wavenumber regions along both spatial directions, together with the relative improvements over the Baseline model. The Baseline model exhibits its largest deviations in the high-wavenumber region, while the Grad-guided model provides only a moderate reduction. In contrast, all three PE-guided models substantially reduce the spectral deviations. In particular, $m=7$ reduces the high-wavenumber deviations by 83.8\% and 84.3\% along $k_x$ and $k_y$, respectively, relative to the Baseline model.

Increasing the ordinal sequence length increases the number of grid points involved in evaluating local ordering relationships, thereby extending the spatial range of the ordinal constraint and providing structural information from broader spatial neighborhoods. This general effect is observed in both HW and IAT turbulence, although their spectral responses differ. In HW turbulence, \(m=3\), \(m=5\), and \(m=7\) achieve the best spectral agreement in the high-, intermediate-, and low-wavenumber regions, respectively. In contrast, IAT generally benefits from longer ordinal sequences, with \(m=7\) achieving the smallest deviations in five of the six direction--scale combinations. These results indicate that the effectiveness of ordinal constraints in preserving different spatial scales depends on the underlying turbulence dynamics.

\section{Conclusion}
\label{4}

In this study, we developed a PE-guided autoencoder--Transformer framework that incorporates differentiable local ordinal constraints into both field reconstruction and latent-space temporal prediction. By penalizing discrepancies in local soft-rank representations, the proposed approach introduces structural information complementary to conventional pointwise and grad-guided objectives, without explicitly enforcing governing-equation residuals.

The framework is evaluated using two plasma turbulence systems: Hasegawa--Wakatani drift-wave turbulence and ion-acoustic turbulence. For reconstruction, the PE-guided approach generally achieved closer agreement with the reference directional power spectra, particularly in the intermediate- and high-wavenumber ranges compared with the Baseline and Grad-guided models. During long-term autoregressive prediction, PE guidance better preserved the local spatial organization and temporal correlations of the electrostatic potential in both turbulence systems. Thus, PE guidance may also support more accurate estimates of turbulent particle transport from the predicted fields.

The effects of ordinal sequence length on multiscale spectral preservation revealed distinct responses in the two turbulence systems. Increasing the sequence length increases the number of neighboring grid points involved in evaluating local ordering relationships, thereby extending the spatial coverage of the ordinal constraint. In HW turbulence, m = 3, 5, and 7 yield the smallest spectral deviations in the high-, intermediate-, and low-wavenumber bands, respectively. In IAT, m = 7 yields the smallest deviations in five of the six band–direction combinations. These results suggest that m can be tuned to improve spectral agreement in the wavenumber band of interest, with the preferred value depending on the turbulence regime.

Taken together, the HW and IAT results show that PE guidance helps reduced-order models preserve multiscale spatial structure and temporal correlations during long-term turbulence prediction. Future work will test whether these improvements lead to more accurate estimates of turbulent particle transport. We will extend the framework to higher-resolution, multi-field plasma turbulence simulations and compare particle diffusivities estimated by tracking particles in the predicted and reference fields.


\ack{This work is supported by the National Magnetic Confinement Fusion Energy Research and Development Program of China (Grant No. 2025YFE03160300).}

\data{The data and code that support the findings of this study are available from the corresponding author upon reasonable request.}

\bibliographystyle{unsrt}
\bibliography{NF}

\clearpage

\appendix

\makeatletter
\let\app@original@seccntformat\@seccntformat
\newcommand*{\app@format@section}{\appendixname~\thesection.\quad}
\renewcommand*{\@seccntformat}[1]{%
  \@ifundefined{app@format@#1}%
    {\app@original@seccntformat{#1}}%
    {\csname app@format@#1\endcsname}%
}
\makeatother

\renewcommand{\thefigure}{A\arabic{figure}}
\setcounter{figure}{0}


\section{Directional power spectra and Jensen–Shannon divergence}
\label{app:jsd}

\subsection{Directional power spectra}
\label{app:jsd.1}

For an electrostatic potential field \(\phi(x,y)\) at a given time, the two-dimensional power spectrum is defined as
\[
P(k_x,k_y)=\left|\mathcal{F}\{\phi(x,y)\}(k_x,k_y)\right|^2,
\]
where \(\mathcal{F}\) denotes the two-dimensional Fourier transform and \(k_x\) and \(k_y\) are the wavenumber components along \(x\) and \(y\), respectively. The directional power spectra are obtained by summing over the other wavenumber component,
\[
E_x(k_x)=\sum_{k_y}P(k_x,k_y),
\qquad
E_y(k_y)=\sum_{k_x}P(k_x,k_y).
\]
These spectra quantify how fluctuation power is distributed across wavenumbers in each direction. We use them to compare the reconstructed and predicted potential fields with the corresponding reference fields.

\subsection{Jensen–Shannon divergence of PE distributions}
\label{app:jsd.2}

For each spatial direction, we use the same \(N\) PE bins for the reference and predicted fields. Let \(P_i\) and \(Q_i\) denote the probability masses in the \(i\)-th bin of the reference and predicted distributions, respectively. The Jensen–Shannon divergence (Lin, 1991) is defined as
\[
D_{\mathrm{JS}}(P\|Q)
=\frac{1}{2}D_{\mathrm{KL}}(P\|M)
+\frac{1}{2}D_{\mathrm{KL}}(Q\|M),
\qquad
M_i=\frac{P_i+Q_i}{2},
\]
where the Kullback–Leibler divergence is
\[
D_{\mathrm{KL}}(P\|M)
=\sum_{i:P_i>0}P_i\log_2\!\left(\frac{P_i}{M_i}\right).
\]
With base-2 logarithms, the JSD is expressed in bits and ranges from 0 to 1. A value of 0 indicates identical distributions, and smaller values indicate closer agreement.


\section{Spatial distributions of reconstruction errors}
\label{app:reconstruction_errors}
\begin{figure}[htbp]
    \centering
    \includegraphics[width=0.9\linewidth]{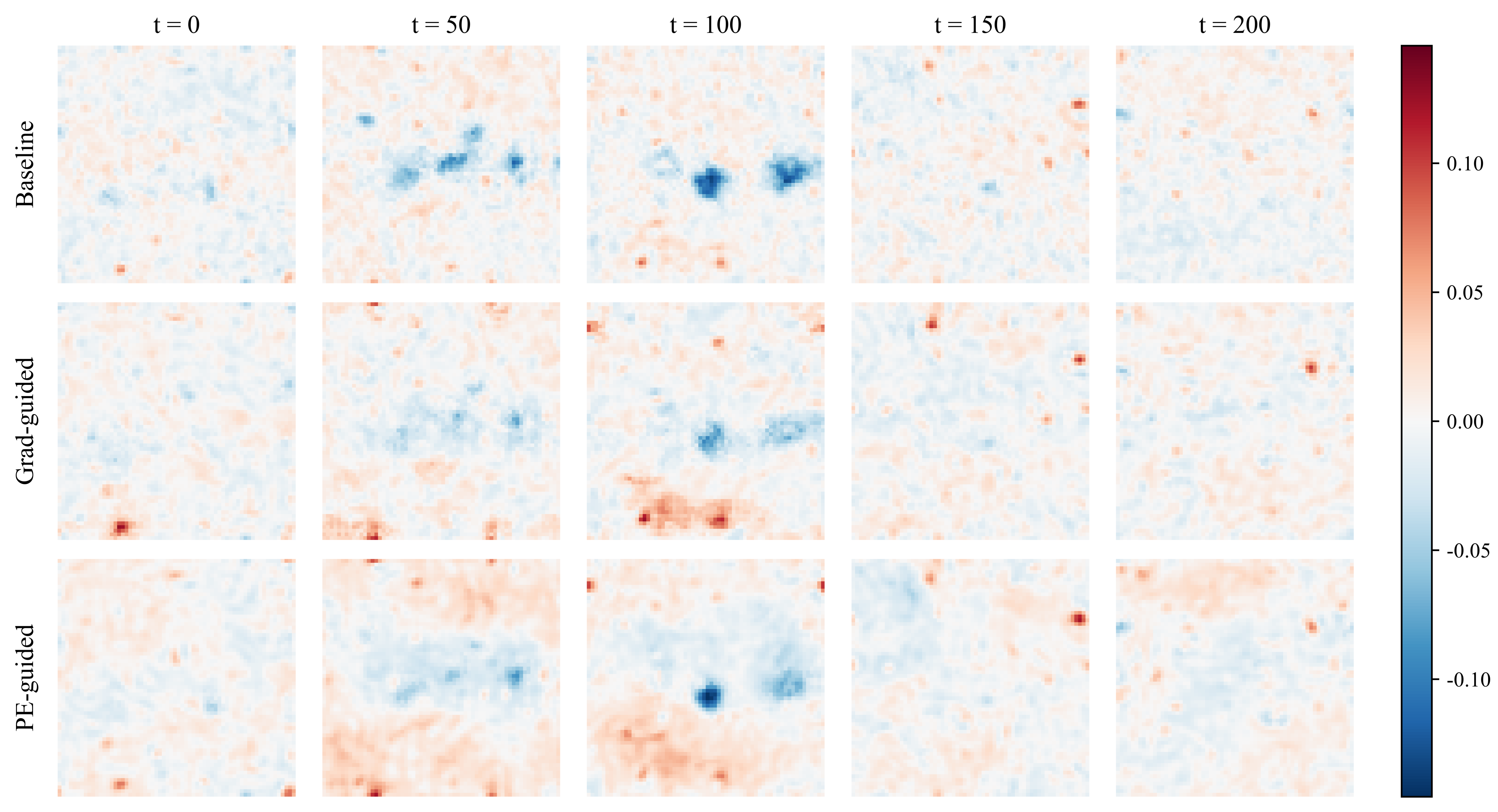}
    \caption{Two-dimensional distributions of the electrostatic potential reconstruction errors for the Baseline, Grad-guided, and PE-guided models in the HW turbulence case.}
    \label{FigA1}
\end{figure}

\begin{figure}[htbp]
    \centering
    \includegraphics[width=0.9\linewidth]{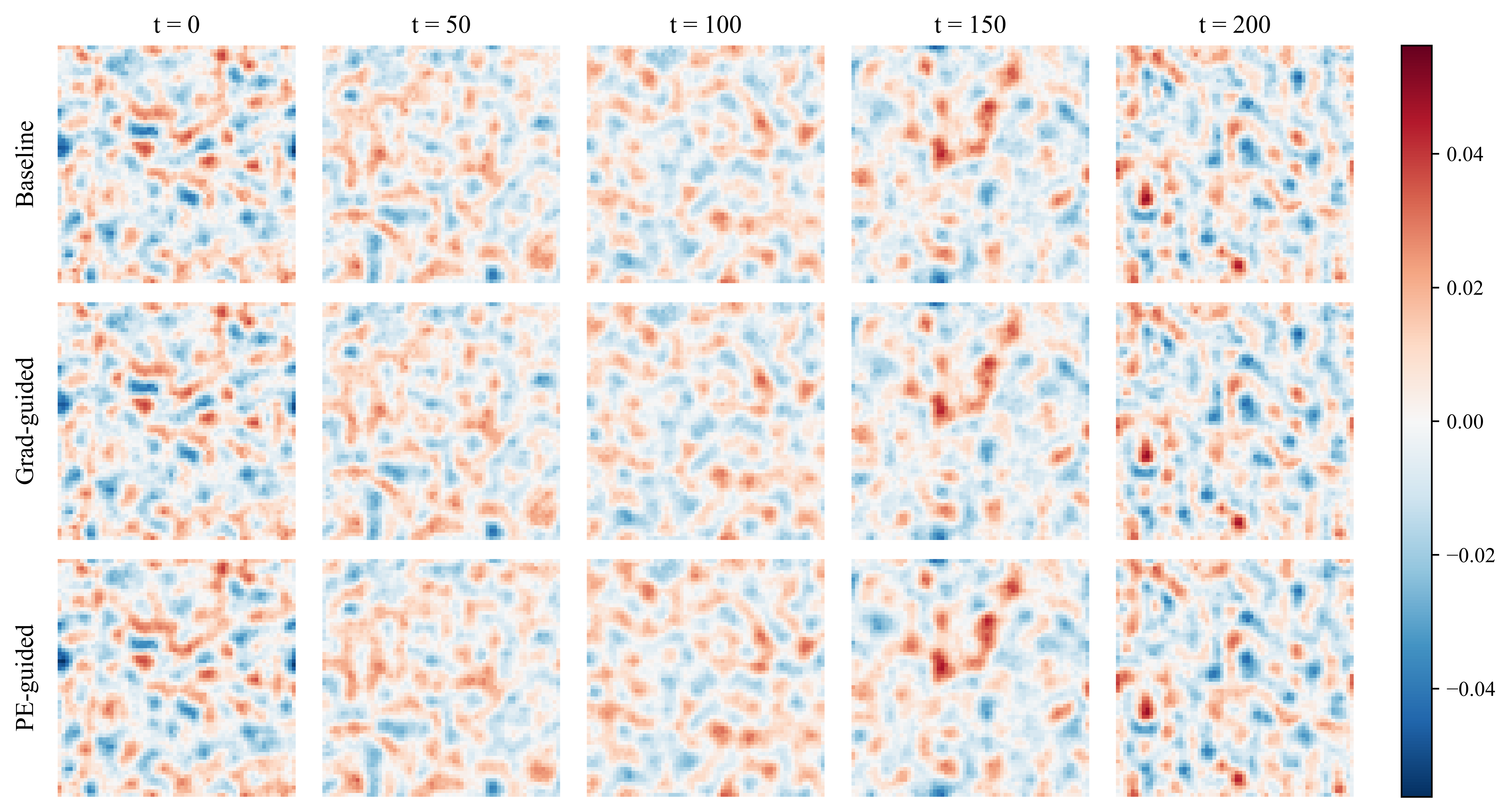}
    \caption{Two-dimensional distributions of the electrostatic potential reconstruction errors for the Baseline, Grad-guided, and PE-guided models in the IAT turbulence case.}
    \label{FigA2}
\end{figure}

To further examine the spatial characteristics of reconstruction errors, which are defined as the difference between original and reconstructed fields, we present their two-dimensional distributions for the HW and IAT turbulence cases in Figs.~\ref{FigA1} and \ref{FigA2}, respectively. For both cases, the PE-guided model uses an ordinal sequence length of $m=3$, consistent with the reconstruction experiments presented in the main text. This analysis is motivated by the pronounced spectral overestimation at intermediate and high wavenumbers observed in the Baseline model. Since the decoder employs transposed convolutions for upsampling, we further examine whether the reconstruction errors exhibit spatial patterns characteristic of checkerboard artifacts. All three models employ the same decoder architecture, allowing the reconstruction error distributions to be compared under identical architectural settings. As shown in Figs.~\ref{FigA1} and \ref{FigA2}, the reconstruction errors are predominantly spatially localized, without apparent regular grid-like patterns in either turbulence case. These observations provide no clear visual evidence of pronounced checkerboard artifacts in the reconstructed fields.

\end{document}